\documentclass[amsmath, amssymb, aps, pra,twocolumn,floatfix,nofootinbib]{revtex4-2}
\usepackage[utf8]{inputenc}
\usepackage[T1]{fontenc}
\usepackage{titlesec}
\usepackage[colorlinks]{hyperref}
\usepackage{amsmath,amssymb}
\usepackage{bbold}
\usepackage{float}
\usepackage{dcolumn}
\usepackage{natbib}
\usepackage{bm}
\usepackage{dsfont}
\usepackage{url}
\usepackage{mathtools}
\usepackage{amsthm}
\usepackage{amsfonts}
\usepackage{braket}
\usepackage{cancel}
\usepackage{bbold}
\usepackage{makecell}
\usepackage[normalem]{ulem}
\usepackage[dvipsnames]{xcolor}
\usepackage{comment}

\usepackage{afterpage}
\usepackage{multirow}
\usepackage{array}

\usepackage[toc,page]{appendix}

\begin{document}
\title{Single-Copy Deterministic Entanglement Concentration and Routing in Star Quantum Networks}
\author{D. A. Kronberg}

\affiliation{Steklov Mathematical Institute, Russian Academy of Sciences, 8 Gubkina Street, Moscow 119991, Russia
\\ dmitry.kronberg@gmail.com
}

\begin{abstract}
We show that deterministic, unit-probability entanglement concentration is achievable in a star-topology quantum network when only a central hub performs a joint measurement on single copies of partially entangled qubit states. Provided Nielsen's condition holds, the protocol requires no joint actions by distant parties and heralds either an EPR pair or a multipartite GHZ state among an unfixed subset of nodes. Furthermore, above a stricter entanglement threshold, the hub enables deterministic entanglement swapping exclusively among peripheral parties.
\end{abstract}

\maketitle

Quantum entanglement \cite{horodecki2009entanglement} serves as a crucial resource for quantum information and underpins the architecture of future quantum networks \cite{kimble2008internet, wehner2018internet}. A central framework for manipulating and transforming entangled states is the class of local operations and classical communication (LOCC) \cite{bennett1996LOCC}. This class relies on how entanglement is distributed across the network, with the two most prominent scenarios being: (i) two parties, each holding a share of one or several bipartite entangled states, and (ii) a star topology, where several parties are linked to a central hub that can perform collective operations.

Multipartite entanglement has numerous applications, primarily in quantum communication and cryptography. In this context, the star topology is crucial for quantum networks where spatially separated parties cannot meet to perform collective operations, yet still require shared entangled states.

Entanglement concentration \cite{bennett1996concentrating} involves obtaining maximally entangled states from pure partially entangled states, which may be more practical for distribution. Nielsen's theorem \cite{nielsen1999conditions} provides a fundamental necessary condition for this process: namely, the product of the largest squared Schmidt coefficients of the initial states must not exceed $1/2$ for deterministic conversion into a single Bell pair. However, the underlying deterministic protocols \cite{hardy1999method, morikoshi2001deterministic} are designed for two parties who share multiple partially entangled pairs. Since both parties must perform collective operations across their respective qubits, this protocol is not directly applicable to a star topology, where the peripheral nodes are spatially separated.

For decades, replicating Nielsen limit in a star topology—where only the central hub performs a joint measurement—has remained an open challenge. Existing approaches either require multiple copies per party \cite{murao1998multiparticle, perseguers2008entanglement} or suffer from a non-zero failure probability, even in the limit of many parties or high initial entanglement \cite{bose1998multiparticle, acin2007entanglement, cuquet2009entanglement}. Consequently, achieving deterministic (unit-probability) entanglement concentration when each peripheral party holds only a single partially entangled qubit has been widely considered unattainable.

Here we show that Nielsen's limit can be achieved for deterministic entanglement concentration in a star topology. Our protocol builds upon a randomization technique recently introduced for error-free subsets discrimination \cite{kronberg2026subsets}, a task closely related to entanglement concentration. In subsets discrimination, this method reveals that measuring nonorthogonal states need not incur errors or inconclusive outcomes: above a critical state-overlap threshold—which, as we show below, directly corresponds to Nielsen's majorization bound—one can extract error-free information about the subset with unit probability. The trade-off is that states within the subset are merged, and the resulting subset partition is unpredictable. Translated to entanglement concentration, this trade-off means that while the overall success probability is unity, the specific subset of parties sharing the final entanglement is not fixed in advance, but is instead heralded by the hub's measurement outcome. Remarkably, unlike standard bipartite protocols \cite{nielsen1999conditions, vidal1999entanglement}, this deterministic procedure can generate multipartite entangled Greenberger-Horne-Zeilinger (GHZ) state among three or more parties. If a bipartite maximally entangled pair is generated, it may be between two peripheral parties or between a peripheral party and the hub.

Furthermore, we show that when the initial entanglement exceeds a higher threshold, entanglement with the central hub can be completely eliminated. In this regime, the hub acts purely as an intermediary that performs deterministic entanglement routing \cite{pant2019routing}—establishing maximally entangled states exclusively among the peripheral parties via generalized entanglement swapping \cite{zukowski1993swapping, bose1999swapping}. In particular, we explicitly demonstrate that deterministic entanglement routing is achievable for a three-party star network, where central hub shares partial entanglement with peripheral nodes, unlike previous studies which require maximally entangled initial states \cite{vardoyan2019stochastic, avis2023analysis}.

Let us consider $N$ peripheral parties, each having a partially entangled state
\begin{equation}
\label{eq:partially_entangled_state}
\begin{split}
    |\psi_i\rangle = \frac{1}{\sqrt 2}(|0\rangle|\varphi_{0, i}\rangle + |1\rangle|\varphi_{1, i}\rangle) \\= \sqrt{\frac{1 + \varepsilon_i}{2}}|++\rangle + \sqrt{\frac{1 - \varepsilon_i}{2}}|--\rangle,
\end{split}
\end{equation}
with parameter $\langle \varphi_{0, i}|\varphi_{1, i}\rangle =\varepsilon_i$, where
\begin{align}
    \label{eq:state_phi_0}
    |\varphi_{0, i}\rangle = \sqrt{\frac{1 + \varepsilon_i}{2}}|+\rangle + \sqrt{\frac{1 - \varepsilon_i}{2}}|-\rangle ,\\
    \label{eq:state_phi_1}
    |\varphi_{1, i}\rangle = \sqrt{\frac{1 + \varepsilon_i}{2}}|+\rangle - \sqrt{\frac{1 - \varepsilon_i}{2}}|-\rangle,
\end{align}
and each participant sends a half of their state to the hub. Below we show that
\begin{enumerate}
    \item If Nielsen's majorization bound for the Schmidt coefficients
\begin{equation}
\label{eq:Nielsen_condition}
    \prod\limits_{i = 1}^{N}\frac{1 + \varepsilon_i}{2} = \frac 12 \  \Leftrightarrow \  \prod\limits_{i = 1}^{N}(1 + \varepsilon_i) = 2^{N - 1}
\end{equation}
    holds, there is a measurement on the hub which generates maximally entangled state between two or more participants. Success probability of entanglement generation is one, while the set of involved participants and their number is unpredictable. If the result is maximal entanglement between two participants, the hub may be one of them. 
    \item For three peripheral nodes, with $\varepsilon_i \approx 0.3054$, deterministic entanglement routing is possible: There is a measurement on the hub which creates maximal entanglement between two or three peripheral parties with success probability of one, and the hub is not involved in this entanglement, hence there is entanglement swapping between the nodes.
\end{enumerate}

Let us first start with a closely connected task of states discrimination, and as a simple example consider two participants (Alice and Bob), each having a partially entangled state, and let the overlaps be $\varepsilon_A$ and  $\varepsilon_B$. They send to the hub the states $\{|\varphi_{0, A}\rangle, |\varphi_{1, A}\rangle\}$ and $\{|\varphi_{0, B}\rangle, |\varphi_{1, B}\rangle\}$, respectively. Let us show that if Nielsen's majorization bound holds for $\{\varepsilon_A, \varepsilon_B\}$, the hub can perform a measurement, which provides one of the following outcomes:
\begin{enumerate}
    \item The hub completely knows the state of Alice;
    \item The hub completely knows the state of Bob;
    \item The hub knows the parity for the bits of Alice and Bob.
\end{enumerate}

The main mathematical tool is observation \cite{kronberg2026subsets} that, for any Gram matrix decomposition
\begin{equation}
\label{eq:Gram_decomposition}
G_{\rm in} = \sum_k p_k G_k,
\end{equation}
there is a quantum channel which maps input states with the Gram matrix $G_{\rm in}$ to the output states with the Gram matrix $G_k$ in case of the $k$-th outcome, which has probability $p_k$. For the states $\{|\varphi_{0, A}\rangle, |\varphi_{1, A}\rangle, |\varphi_{0, B}\rangle, |\varphi_{1, B}\rangle\}$, consider the decomposition
\begin{equation}
\begin{split}
G_{\rm in} = G_A\otimes G_B &= \begin{pmatrix}
1 & \varepsilon_B & \varepsilon_A & \varepsilon_A\varepsilon_B \\
\varepsilon_B & 1 & \varepsilon_A\varepsilon_B & \varepsilon_A \\
\varepsilon_A & \varepsilon_A\varepsilon_B & 1 & \varepsilon_B \\
\varepsilon_A\varepsilon_B & \varepsilon_A & \varepsilon_B & 1
\end{pmatrix} \\
=\varepsilon_B \begin{pmatrix}
1 & 1 & 0 & 0 \\
1 & 1 & 0 & 0 \\
0 & 0 & 1 & 1 \\
0 & 0 & 1 & 1
\end{pmatrix} &+ \varepsilon_A \begin{pmatrix}
1 & 0 & 1 & 0 \\
0 & 1 & 0 & 1 \\
1 & 0 & 1 & 0 \\
0 & 1 & 0 & 1
\end{pmatrix} + \varepsilon_A\varepsilon_B\begin{pmatrix}
1 & 0 & 0 & 1 \\
0 & 1 & 1 & 0 \\
0 & 1 & 1 & 0 \\
1 & 0 & 0 & 1
\end{pmatrix}.
\end{split}
\end{equation}
For these states, it is exactly the three options: with probabilities $\varepsilon_B$ and $\varepsilon_A$, hub knows the signal of Alice or Bob respectively (because corresponding output states are orthogonal), and with probability $\varepsilon_A\varepsilon_B$, hub knows the parity of Alice and Bob. With this measurement, there is no error or inconclusive result, if
\begin{equation}
    \varepsilon_A + \varepsilon_B + \varepsilon_A\varepsilon_B = 1 \ \Leftrightarrow \ (1 + \varepsilon_A)(1 + \varepsilon_B) = 2,
\end{equation}
which is exactly Nielsen's majorization bound (\ref{eq:Nielsen_condition}).

\begin{figure}[t]
\centering
\includegraphics[width=0.9\linewidth]{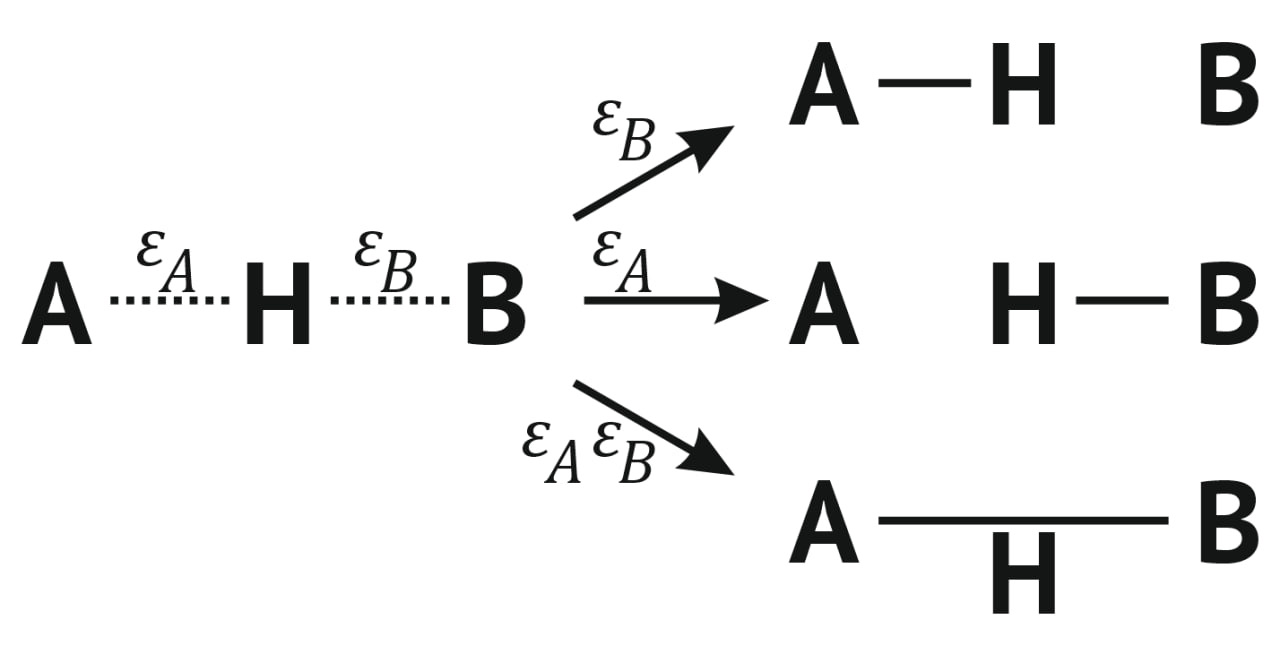}
\caption{Three options for creating maximally entangled state between two nodes, when two peripheral parties share partial initial entanglement with the central hub. Entanglement parameters $\varepsilon_A$ and $\varepsilon_B$ are connected with output probabilities.}
\label{fig:Alice_and_Bob}
\end{figure}

If Alice and Bob send the halves of entangled states (\ref{eq:partially_entangled_state}), the hub may use the same Kraus operators as for the measurement, which orthogonalizes some of the states $\{|\varphi_{0, i}\rangle,  |\varphi_{1, i}\rangle\}$. In this case (see Fig.\ref{fig:Alice_and_Bob}), two first outcomes correspond to creating maximally entangled state between the hub and Alice/Bob, while the third outcome corresponds to entanglement swapping, i.e. creating maximally entangled state between Alice and Bob, who were not entangled before the operation. Appendix \ref{app:entanglement} explicitly shows this action for these states.

Hence, under conditions of Nielsen's theorem, one can create entanglement with star topology, without collective operations of the remote parties. Let us now show that it is valid for arbitrary number of peripheral nodes.

Let us again consider both the task of subsets discrimination, which allows to create Kraus operators, and the task of entanglement concentration/routing, which applies these operators to the partially entangled states, resulting in maximal entanglement. And let us make use of the randomization, i.e., we do not try to predict which subsets would be discriminated, or which participants would be involved in final entanglement.

To parametrize the set of output entangled states, let us consider a nonzero binary string $\bar s$ of $N$ bits, there are $2^N - 1$ possible strings. Denote as $K$ a number of nonzero elements in $\bar s$, thus each $\bar s$ corresponds to a set of $K$ peripheral parties. If $K = 1$, the state of one peripheral party becomes known in subset discrimination task, and maximal entanglement between the hub and this peripheral node arises in entanglement concentration task. For $K \geq 2$, parity of the corresponding peripheral nodes is known, and the entangled state is a uniform superposition of $N$-qubit states with a given parity at nonzero positions of $\bar s$, i.e., superposition of states $|\bar i\rangle$ of $N$ qubits, where $\bar s \cdot \bar i^T$ is equal. For example, for $N = 4$, $K = 3$, and for $\bar s = \begin{pmatrix}
    1 & 1 & 0 & 1
\end{pmatrix}$, these are the states
\begin{eqnarray}
    |\psi_0^{\bar s}\rangle = \frac{1}{2}(|0000\rangle + |0101\rangle + |1001\rangle + |1100\rangle), \\
    |\psi_1^{\bar s}\rangle = \frac{1}{2}(|0001\rangle + |0100\rangle + |1000\rangle + |1101\rangle),
\end{eqnarray}
with parity $0$ and $1$, respectively. These states are equivalent to the GHZ states of three participants $\frac{1}{\sqrt 2}(|+++\rangle \pm |---\rangle)$, and they are maximally entangled. Generally, there are $C_N^K$ possible participants subsets, which may share the states of the given form, where $C_N^K$ is the binomial coefficient.

For any string $\bar s$, it is straightforward to write the Gram matrix $G_{\bar s}$ which corresponds to discrimination between the subsets with different parity at nonzero positions of $\bar s$. Let this matrix have $g_{\bar i\,\bar j} = 1$ elements at positions where $\bar s \cdot \bar i^T = \bar s \cdot \bar j^T$, and $g_{\bar i\,\bar j} = 0$ otherwise. Lemma in Ref.\cite{kronberg2026subsets} provides Kraus operator for subsets discrimination / entanglement concentration, based on each Gram matrix. The corresponding Kraus operator maps the $N$ hub qubits onto a single effective qubit, distinguishing the even- and odd-parity subsets.

Now we want to be sure that there is a set of probabilities $\{p_{\bar s}\}$ for each subsets division, which allows for summation to identity
\begin{equation}
    G_{\rm in} = \bigotimes_{i=1}^N\begin{pmatrix}
        1 & \varepsilon_i \\
        \varepsilon_i & 1
    \end{pmatrix} = \sum_{\bar s} p_{\bar s} G_{\bar s}.
\end{equation}

Consider the strings $\bar i$ and $\bar j$. The element $g_{\bar i\,\bar j}$ for $G_{\rm in}$ depends on the positions $k$ where $\bar i(k) \neq \bar j(k)$. And if $\bar s \cdot \bar i^T = \bar s \cdot \bar j^T$, the $\bar i$ and $\bar j$ are from the same subset for subset division given by $\bar s$, thus $g_{\bar i\,\bar j}$ for $G_{\bar s}$ is one, and $p_{\bar s}$ is involved in the equation, which reads
\begin{equation}
\label{eq:SLAE_general}
    \sum_{\bar s\neq \bar 0:\bar s \cdot \bar i^T = \bar s \cdot \bar j^T}p_{\bar s} = \prod_{k  =1}^N\varepsilon_k^{\bar i(k)\oplus\bar j(k)},
\end{equation}
and we have $2^N$ equations for $2^N - 1$ variables $p_{\bar s}$.

Now observe that if one adds all-zeros string $\bar s = \bar 0$ to (\ref{eq:SLAE_general}), with zero solution $p_{\bar 0} = 0$, the corresponding matrix for linear system $Ax= b$ would get one all-ones column, and takes a simple form
\begin{equation}
    A = \begin{pmatrix}
        1 & 1 \\
        1 & 0
    \end{pmatrix}^{\otimes N},
\end{equation}
and the right-hand side also has product form
\begin{equation}
    b = \bigotimes\limits_{i=1}^N\begin{pmatrix}
    1 \\ \varepsilon_i.
\end{pmatrix}.
\end{equation}

After the substitutution $h_{ij} = 2a_{ij} - 1$, the system has a Walsh–Hadamard matrix $H^{\otimes N}$, and becomes
\begin{equation}
\label{eq:SLAE_WH}
    H^{\otimes N}x = 2b - J,
\end{equation}
with all-ones column $J$, and the solution reads
\begin{equation}
\label{eq:SLAE_solutio}
    x = \frac{2}{2^N}H^{\otimes N}b - \frac{1}{2^N}H^{\otimes N}J.
\end{equation}

The first element is zero, and it leads directly to Nielsen's majorization bound (\ref{eq:Nielsen_condition}) for the set of scalar products $\{\varepsilon_i\}_i$. For other elements, $H^{\otimes N}J$ is zero, and the solutions take simple form
\begin{equation}
    x = \frac{2}{2^N}H^{\otimes N}b = \bigotimes\limits_{i=1}^N\left[\begin{pmatrix}
    1 & 1 \\ 
    1 & -1
\end{pmatrix}\begin{pmatrix}
    1 \\ \varepsilon_i
\end{pmatrix}\right] = \frac{2}{2^N}\bigotimes\limits_{i=1}^N\begin{pmatrix}
    1 + \varepsilon_i \\ 1 - \varepsilon_i
\end{pmatrix},
\end{equation}
which, after the substitution
\begin{equation}
    q_i = \frac{1 - \varepsilon_i}{1 + \varepsilon_i},
\end{equation}
becomes
\begin{equation}
    x = \frac{2}{2^N}\prod_{i=1}^N(1 + \varepsilon_i)\bigotimes\limits_{i=1}^N\begin{pmatrix}
    1 \\ q_i
\end{pmatrix} = \bigotimes\limits_{i=1}^N\begin{pmatrix}
    1 \\ q_i
\end{pmatrix}.
\end{equation}

As a result, for probability $p_{\bar s}$ of the entangled state associated with string $\bar s$ (if $K \geq 2$, there are two such states with coinciding probabilities), we have
\begin{equation}
\label{eq:solution_general}
    p_{\bar s} = \prod_{k:\bar s(k) = 1}q_k,
\end{equation}
and all these probabilities sum to identity according to the first row of original system $Ax = b$, thus there is no failure for the proposed measurement, if Nielsen conditions (\ref{eq:Nielsen_condition}) holds.

If the initial entanglement exceeds Nielsen's bound ($\prod_i(1+\varepsilon_i) < 2^{N-1}$), the parties can first deterministically dilute their states locally to saturate Eq.(\ref{eq:Nielsen_condition}), or one can try to change the probabilities $p_{\bar s}$, say, to increase multipartite entanglement probability. But for partial entanglement below Nielsen's bound, one may also consider entanglement concentration, in this case nonzero failure probability appears. The corresponding Gram matrix is all-ones matrix, and it is exactly the Gram matrix for zero string $\bar s = \bar 0$, hence linear system (\ref{eq:SLAE_general}) with one more extra column for $\bar s = \bar 0$ is valid for this case, while the corresponding first solution
\begin{equation}
    p_0 = \frac{2}{2^N}\prod_{i=1}^N(1 + \varepsilon_i) - 1,
\end{equation}
is not zero any more, and it is failure probability. Other solutions read
\begin{equation}
\label{eq:solution_with_failure}
    p_{\bar s} = (1 + x_0)\prod_{k:\bar s(k) = 1}q_k.
\end{equation}

It allows to extrapolate this method for smaller initial entanglement of the participants.

With the proposed method, entanglement between the hub and one of the participants (one nonzero bit in $\bar s$) is the most likely result, which follows from (\ref{eq:solution_general}). But entanglement swapping may be more preferable, when hub just establishes entanglement between the peripheral parties, without being the part of the resulting entangled state. 

For linear system in Eq.(\ref{eq:SLAE_general}), it means that $p_{\bar s}$ must be zero for all $\bar s$ with one non-zero element. In this case, system (\ref{eq:SLAE_general}) becomes inconsistent for the rest of $p_{\bar s}$, if initial entanglement corresponds to Nielsen's bound. But for larger initial entanglement, we can add extra variables to such a system by considering other maximally entangled states. Above, only positive coefficients for the output entangled states were used, but the states of the form $\frac{1}{\sqrt 2}(|00\rangle - |11\rangle)$ and $\frac{1}{\sqrt 2}(|01\rangle - |10\rangle)$ are also maximally entangled, and they might be valid output states as well. In this case, the Gram matrices may also have $-1$ elements, which can make the linear system consistent.

For example, it works for $N = 3$ peripheral parties each having partially entangled state with the parameter $\varepsilon \approx 0.3054$. The corresponding Gram matrices and modified linear system (\ref{eq:SLAE_general}) are given in Appendix \ref{app:routing}, and the solution for the resulting linear system reads
\begin{align}
\label{eq:routing3_solution1}
p_{2+} &= \frac 12(3\varepsilon + \varepsilon^2), \\
p_{2-} &= \frac 12(3\varepsilon - \varepsilon^2), \\
\label{eq:routing3_solution3}
p_3 &= \varepsilon^2 - \frac 13 \varepsilon^3,
\end{align}
where $p_{2+}$ is probability for generating $\frac{1}{\sqrt 2}(|00\rangle + |11\rangle)$ or $\frac{1}{\sqrt 2}(|01\rangle + |10\rangle)$ between two participants, $p_{2-}$ is probability of obtaining $\frac{1}{\sqrt 2}(|00\rangle - |11\rangle)$ or $\frac{1}{\sqrt 2}(|01\rangle - |10\rangle)$, and $p_3$ is probability of the GHZ state.

The linear system also leads to condition on inner product $\varepsilon$, which is stricter than the one provided by Nielsen's theorem, and it reads
\begin{equation}
\label{eq:3_participants_sp_1_no_hub_condition}
    \varepsilon^3 - 3 \varepsilon^2 - 9 \varepsilon + 3 = 0,
\end{equation}
with the solution $\varepsilon =1 + 4\cos\frac{13\pi}{9} \approx 0.3054$. Numerical results show that as the number of peripheral nodes increases, each node requires less initial entanglement—a qualitative scaling analogous to that of Nielsen's bound (4). For example, for $N = 4$ peripheral nodes, an overlap parameter of $\varepsilon \approx 0.4672$ suffices for deterministic entanglement routing. However, determining the minimal entanglement threshold for deterministic routing across an arbitrary number of nodes remains an open question.

Therefore, adding entangled states with additional local phase shifts may help to solve the task of entanglement swapping, the problem reduces to solving a linear system, generally without a closed-form solution (\ref{eq:solution_general}).

To conclude, we have shown that one measurement on central hub is enough for single-copy deterministic entanglement concentration, when Nielsen’s theorem for partial entanglement holds. For larger amount of initial entanglement, this method allows to perform deterministic entanglement routing in quantum networks, even when partially entangled states are shared between the peripheral nodes and hub.

For every peripheral node, the probability to be included in the final maximally entangled state remains strictly below unity, in full agreement with single-copy bipartite limits \cite{lo2001concentrating, vidal1999entanglement}. However, from the perspective of the central hub and the network as a whole, these mutually exclusive outcomes combine into a deterministic, unit-probability event, guaranteeing that maximal entanglement is always established across the network. And non-predictability of the nodes involved in final entanglement allows to achieve overall success probability one, which may not be achieved for any fixed set of nodes.

In the proposed scheme, the central hub must be able to perform collective measurement, but its Kraus operators (\ref{eq:Kraus_operators}) involve $A^{-1}$, which is decomposed in single qubit gates, and subsequent operations $\{B_k\}$ are parity measurements with two-qubit gates, hence the overall operation does not look extremely complex.

Remarkably, this process sometimes generates multipartite entangled states, which may be used for conference key or quantum secret sharing. Moreover, it is even possible to exclude bipartite entanglement from quantum routing altogether, generating exclusively multipartite GHZ-like states. In particular, for $N = 5$ peripheral nodes with $\varepsilon\approx 0.3724$, deterministic routing produces only three-, four-, and five-party GHZ-like states, while we leave a general analytical treatment for arbitrary N to future work.

This method may also work in subsets discrimination mode, when peripheral nodes send nonorthogonal states, and the proposed observable may establish a common key, whose rigorous security proof remains to be established in future studies. Success probability one is a strict requirement for hub, which has potential for measurement device independency, since, intuitively, it is hard to perform malicious error-free measurement of nonorthogonal states with unit success probability.

The author thanks Pavel Sekatski and Anton Trushechkin for stimulating discussions and valuable guidance during the early stages of this work.

\bibliography{references}

\clearpage
\onecolumngrid
\appendix
\section*{APPENDIX}

\section{Entanglement concentration for two peripheral nodes}
\label{app:entanglement}

Let us illustrate how the Kraus operators for subsets discrimination perform entanglement concentration, for the example of Alice and Bob sending nonorthogonal states (or, equivalently, halves of partially entangled states) to a central hub. Consider the states $\{|\varphi_{0, A}\rangle, |\varphi_{1, A}\rangle\}$ for Alice, and $|\varphi_{0, B}\rangle, |\varphi_{1, B}\}$ for Bob, where
\begin{align}
    \label{eq:statesAB_0}
    |\varphi_{0, A}\rangle = \cos\varphi_A|+\rangle + \sin\varphi_A|-\rangle, \quad |\varphi_{0, B}\rangle = \cos\varphi_B|+\rangle + \sin\varphi_B|-\rangle, \\
    \label{eq:statesAB_1}
    |\varphi_{1, A}\rangle = \cos\varphi_A|+\rangle - \sin\varphi_A|-\rangle, \quad |\varphi_{1, B}\rangle = \cos\varphi_B|+\rangle - \sin\varphi_B|-\rangle,
\end{align}
thus,
\begin{equation}
    \cos\varphi_A = \sqrt{\frac{1 + \varepsilon_A}{2}}, \ \cos\varphi_B = \sqrt{\frac{1 + \varepsilon_B}{2}}.
\end{equation}

For decomposition (\ref{eq:Gram_decomposition}) of the Gram matrix, the possible Kraus operators, according to Lemma in \cite{kronberg2026subsets}, may take the form
\begin{equation}
\label{eq:Kraus_operators}
    M_k = \sqrt{p_k} B_k A^{-1}.
\end{equation}

Here, $p_k$ is the probability of the $k$-th outcome, $A$ is matrix of coefficients of input vectors in some orthonormal basis. A possible option is $A = \sqrt{G_{\rm in}}$, but a more convenient choice for nonorthogonal states $\{|\varphi_{0, A}\rangle|\varphi_{0, B}\rangle, |\varphi_{0, A}\rangle|\varphi_{1, B}\rangle_B, |\varphi_{1, A}\rangle|\varphi_{0, B}\rangle, |\varphi_{1, A}\rangle|\varphi_{1, B}\rangle\}$, which are measured on the hub, is
\begin{equation}
    A = \begin{pmatrix}
        \cos\varphi_A\cos\varphi_B & \cos\varphi_A\cos\varphi_B & \cos\varphi_A\cos\varphi_B & \cos\varphi_A\cos\varphi_B \\
        \cos\varphi_A\sin\varphi_B & -\cos\varphi_A\sin\varphi_B & \cos\varphi_A\sin\varphi_B & -\cos\varphi_A\sin\varphi_B \\
        \sin\varphi_A\cos\varphi_B & \sin\varphi_A\cos\varphi_B & -\sin\varphi_A\cos\varphi_B & -\sin\varphi_A\cos\varphi_B \\
        \sin\varphi_A\sin\varphi_B & -\sin\varphi_A\sin\varphi_B & -\sin\varphi_A\sin\varphi_B & \sin\varphi_A\sin\varphi_B
    \end{pmatrix}.
\end{equation}

Operator $A^{-1}$ maps the states $\{|\varphi_{0, A}\rangle|\varphi_{0, B}\rangle, |\varphi_{0, A}\rangle|\varphi_{1, B}\rangle_B, |\varphi_{1, A}\rangle|\varphi_{0, B}\rangle, |\varphi_{1, A}\rangle|\varphi_{1, B}\rangle\}$ to orthogonal states, which we denote as $\{|e_{00}\rangle, |e_{01}\rangle, |e_{10}\rangle, |e_{11}\rangle\}$. Then operator $B_k$ in (\ref{eq:Kraus_operators}) merges the states to orthogonal states, say, $|0\rangle$ and $|1\rangle$, which correspond to two subsets, discriminated in case of the $k$-th outcome. Let us denote these outcomes as $\{A, B, P\}$ (for knowing the state of Alice/Bob, and for parity), and operators $\{B_k\}$ take the form
\begin{align}
    B_A = |0\rangle(\langle e_{00}| + \langle e_{01}|) + |1\rangle(\langle e_{10}| + \langle e_{11}|), \\
    B_B = |0\rangle(\langle e_{00}| + \langle e_{10}|) + |1\rangle(\langle e_{01}| + \langle e_{11}|), \\
    B_P = |0\rangle(\langle e_{00}| + \langle e_{11}|) + |1\rangle(\langle e_{01}| + \langle e_{10}|).
\end{align}

It is straightforward to see that $B_k^\dagger B_k = G_k$ for every $k$, and
\begin{equation}
    \sum_k M_k^\dagger M_k = A^{-1}{}^\dagger (\sum_k p_kB_k^\dagger B_k)A^{-1} = A^{-1}{}^\dagger (\sum_k p_kG_k)A^{-1} = A^{-1}{}^\dagger G_{\rm in}A^{-1} = I.
\end{equation}

Therefore, Kraus operators read
\begin{align}
    M_A &= \begin{pmatrix}
        \sin\varphi_A\cos\varphi_B & 0 & \frac{1}{\sqrt 2} & 0 \\
        \sin\varphi_A\cos\varphi_B & 0 & -\frac{1}{\sqrt 2} & 0
    \end{pmatrix}, \\
    M_B &= \begin{pmatrix}
        \cos\varphi_A\sin\varphi_B & \frac{1}{\sqrt 2} & 0 & 0 \\
        \cos\varphi_A\sin\varphi_B & -\frac{1}{\sqrt 2} & 0 & 0
    \end{pmatrix}, \\
    M_P &= \begin{pmatrix}
        \sin\varphi_A\sin\varphi_B & 0 & 0 & \frac{1}{\sqrt 2} \\
        \sin\varphi_A\sin\varphi_B & 0 & 0 & -\frac{1}{\sqrt 2}
    \end{pmatrix},
\end{align}
and, taking into account Nielsen's theorem condition $\cos\varphi_A\cos\varphi_B = \frac{1}{\sqrt 2}$, one can easily check, by calculating $M_kA$, that these operators orthogonalize the subsets of the states $\{|\varphi_{0, A}\rangle|\varphi_{0, B}\rangle, |\varphi_{0, A}\rangle|\varphi_{1, B}\rangle_B, |\varphi_{1, A}\rangle|\varphi_{0, B}\rangle, |\varphi_{1, A}\rangle|\varphi_{1, B}\rangle\}$, because corresponding output qubits are orthogonal.

Now let us consider action of these Kraus operator on the halves of partially entangled states. For extended space, it is action of
$\{I_A\otimes M_k\otimes I_B\}$ operators on the states $|\psi_A\rangle\otimes|\psi_B\rangle$, where $|\psi_i\rangle$ have the form (\ref{eq:partially_entangled_state}) with corresponding $\varepsilon_i$. Let us look at the normalized states in case of each outcome.
\begin{itemize}
    \item In case of $A$ outcome, the state reads
\begin{equation}
    |\Psi\rangle_A = \frac 12(|+++\rangle + |+-+\rangle + |-++\rangle - |--+\rangle) = \frac{1}{\sqrt 2}(|0\rangle_A\otimes|+\rangle_H + |1\rangle_A\otimes|-\rangle_H)\otimes|+\rangle_B,
\end{equation}
    hence, entangled state between Alice and the hub was generated, and Bob's state collapsed to $|+\rangle$. Recall that in original state (\ref{eq:partially_entangled_state}) Bob had larger $|+\rangle$ amplitude, and in case of 'failure' of entanglement generation Bob obtains this state.
    \item In case of $B$ outcome, the output state reads
\begin{equation}
    |\Psi\rangle_B = \frac 12(|+++\rangle + |++-\rangle + |+-+\rangle - |+--\rangle) = |+\rangle_A\otimes\frac{1}{\sqrt 2}(|+\rangle_H\otimes|0\rangle_B + |-\rangle_H\otimes|1\rangle_B),
\end{equation}
    and, similarly, it is maximally entangled state between the hub and Bob, while Alice has state $|+\rangle$.
    \item In case of $P$ outcome, the participants have
\begin{equation}
\begin{split}
    |\Psi\rangle_P &= \frac 12(|+++\rangle + |+-+\rangle + |-+-\rangle - |---\rangle) \\ &=\frac 12\left[|+\rangle_H(|0\rangle_A\otimes|0\rangle_B + |1\rangle_A\otimes|1\rangle_B) + |-\rangle_H\right(|0\rangle_A\otimes|1\rangle_B - |1\rangle_A\otimes|0\rangle_B)] \\ &= \frac{1}{\sqrt 2}(|0\rangle_H\otimes|\Phi_+\rangle_{AB} + |1\rangle_H\otimes|\Psi_+\rangle_{AB}),
\end{split}
\end{equation}
    hence, it is maximally entangled state between Alice and Bob, and type of this state is determined by measurement outcome on the hub. This outcome, unlike the previous cases, should be sent to Alice and Bob.
\end{itemize}

Therefore, if Nielsen's theorem condition holds for partially entangled states of Alice and Bob, measurement on the hub provides maximally entangled state for the participants, and there is no failure for this entanglement concentration.

\section{Entanglement routing for three peripheral parties}
\label{app:routing}

Consider three peripheral nodes (A, B, and C), each sharing with the hub a partially entangled state (\ref{eq:partially_entangled_state}) with parameter $\varepsilon$. Let us now show, that for $\varepsilon \approx 0.3054$, they can perform deterministic entanglement routing, i.e., measurement on the hub provides maximally entangled state between two or three peripheral nodes, which does not involve entanglement with the hub.

We should solve linear system of the form (\ref{eq:SLAE_general}), but with extended set of the Gram matrices, which include matrices with $-1$ elements, and do not include Gram matrices for determining one node's state.

For parity between two nodes, $A$ and $B$, the Gram matrix read
\begin{equation}
    G_{AB} = \begin{pmatrix}
1 & 0 & 0 & 1 \\
0 & 1 & 1 & 0 \\
0 & 1 & 1 & 0 \\
1 & 0 & 0 & 1
\end{pmatrix} \otimes \begin{pmatrix}
        1 & 1 \\
        1 & 1
    \end{pmatrix} = \begin{pmatrix}
1 & 1 & 0 & 0 & 0 & 0 & 1 & 1 \\
1 & 1 & 0 & 0 & 0 & 0 & 1 & 1 \\
0 & 0 & 1 & 1 & 1 & 1 & 0 & 0 \\
0 & 0 & 1 & 1 & 1 & 1 & 0 & 0 \\
0 & 0 & 1 & 1 & 1 & 1 & 0 & 0 \\
0 & 0 & 1 & 1 & 1 & 1 & 0 & 0 \\
1 & 1 & 0 & 0 & 0 & 0 & 1 & 1 \\
1 & 1 & 0 & 0 & 0 & 0 & 1 & 1
\end{pmatrix}
\end{equation}
the two remaining Gram matrices have the form
\begin{equation}
    G_{AC} = \begin{pmatrix}
1 & 0 & 1 & 0 & 0 & 1 & 0 & 1 \\
0 & 1 & 0 & 1 & 1 & 0 & 1 & 0 \\
1 & 0 & 1 & 0 & 0 & 1 & 0 & 1 \\
0 & 1 & 0 & 1 & 1 & 0 & 1 & 0 \\
0 & 1 & 0 & 1 & 1 & 0 & 1 & 0 \\
1 & 0 & 1 & 0 & 0 & 1 & 0 & 1 \\
0 & 1 & 0 & 1 & 1 & 0 & 1 & 0 \\
1 & 0 & 1 & 0 & 0 & 1 & 0 & 1
\end{pmatrix}, \quad
    G_{BC} = \begin{pmatrix}
1 & 0 & 0 & 1 & 1 & 0 & 0 & 1 \\
0 & 1 & 1 & 0 & 0 & 1 & 1 & 0 \\
0 & 1 & 1 & 0 & 0 & 1 & 1 & 0 \\
1 & 0 & 0 & 1 & 1 & 0 & 0 & 1 \\
1 & 0 & 0 & 1 & 1 & 0 & 0 & 1 \\
0 & 1 & 1 & 0 & 0 & 1 & 1 & 0 \\
0 & 1 & 1 & 0 & 0 & 1 & 1 & 0 \\
1 & 0 & 0 & 1 & 1 & 0 & 0 & 1
\end{pmatrix}.
\end{equation}

Their combination, which corresponds to output matrix for randomized discrimination between corresponding subsets (which, for entanglement concentration, is creating $|\Phi^+\rangle$ or $|\Psi^+\rangle$ states between two random peripheral nodes), read
\begin{equation}
    G_{2+} = \frac 13(G_{AB} + G_{AC} + G_{BC}) = \begin{pmatrix}
1 & \frac{1}{3} & \frac{1}{3} & \frac{1}{3} & \frac{1}{3} & \frac{1}{3} & \frac{1}{3} & 1 \\
\frac{1}{3} & 1 & \frac{1}{3} & \frac{1}{3} & \frac{1}{3} & \frac{1}{3} & 1 & \frac{1}{3} \\
\frac{1}{3} & \frac{1}{3} & 1 & \frac{1}{3} & \frac{1}{3} & 1 & \frac{1}{3} & \frac{1}{3} \\
\frac{1}{3} & \frac{1}{3} & \frac{1}{3} & 1 & 1 & \frac{1}{3} & \frac{1}{3} & \frac{1}{3} \\
\frac{1}{3} & \frac{1}{3} & \frac{1}{3} & 1 & 1 & \frac{1}{3} & \frac{1}{3} & \frac{1}{3} \\
\frac{1}{3} & \frac{1}{3} & 1 & \frac{1}{3} & \frac{1}{3} & 1 & \frac{1}{3} & \frac{1}{3} \\
\frac{1}{3} & 1 & \frac{1}{3} & \frac{1}{3} & \frac{1}{3} & \frac{1}{3} & 1 & \frac{1}{3} \\
1 & \frac{1}{3} & \frac{1}{3} & \frac{1}{3} & \frac{1}{3} & \frac{1}{3} & \frac{1}{3} & 1
\end{pmatrix}.
\end{equation}

Now, let us add the states $|\Phi^-\rangle$ and $|\Psi^-\rangle$, the corresponding Gram matrices have the form
\begin{equation}
    G_{AB}^- = \begin{pmatrix}
1 & 0 & 0 & -1 \\
0 & 1 & -1 & 0 \\
0 & -1 & 1 & 0 \\
-1 & 0 & 0 & 1
\end{pmatrix} \otimes \begin{pmatrix}
        1 & 1 \\
        1 & 1
    \end{pmatrix} = \begin{pmatrix}
 1 &  1 &  0 &  0 &  0 &  0 & -1 & -1 \\
 1 &  1 &  0 &  0 &  0 &  0 & -1 & -1 \\
 0 &  0 &  1 &  1 & -1 & -1 &  0 &  0 \\
 0 &  0 &  1 &  1 & -1 & -1 &  0 &  0 \\
 0 &  0 & -1 & -1 &  1 &  1 &  0 &  0 \\
 0 &  0 & -1 & -1 &  1 &  1 &  0 &  0 \\
-1 & -1 &  0 &  0 &  0 &  0 &  1 &  1 \\
-1 & -1 &  0 &  0 &  0 &  0 &  1 &  1
\end{pmatrix},
\end{equation}
and two other matrices are
\begin{equation}
    G_{AC}^- = \begin{pmatrix}
 1 &  0 &  1 &  0 &  0 & -1 &  0 & -1 \\
 0 &  1 &  0 &  1 & -1 &  0 & -1 &  0 \\
 1 &  0 &  1 &  0 &  0 & -1 &  0 & -1 \\
 0 &  1 &  0 &  1 & -1 &  0 & -1 &  0 \\
 0 & -1 &  0 & -1 &  1 &  0 &  1 &  0 \\
-1 &  0 & -1 &  0 &  0 &  1 &  0 &  1 \\
 0 & -1 &  0 & -1 &  1 &  0 &  1 &  0 \\
-1 &  0 & -1 &  0 &  0 &  1 &  0 &  1
\end{pmatrix}, \quad
    G_{BC}^- = \begin{pmatrix}
 1 &  0 &  0 & -1 &  1 &  0 &  0 & -1 \\
 0 &  1 & -1 &  0 &  0 &  1 & -1 &  0 \\
 0 & -1 &  1 &  0 &  0 & -1 &  1 &  0 \\
-1 &  0 &  0 &  1 & -1 &  0 &  0 &  1 \\
 1 &  0 &  0 & -1 &  1 &  0 &  0 & -1 \\
 0 &  1 & -1 &  0 &  0 &  1 & -1 &  0 \\
 0 & -1 &  1 &  0 &  0 & -1 &  1 &  0 \\
-1 &  0 &  0 &  1 & -1 &  0 &  0 &  1
\end{pmatrix},
\end{equation}
and matrix for their randomized combination reads
\begin{equation}
G_{2-} = \begin{pmatrix}
1 & \frac{1}{3} & \frac{1}{3} & -\frac{1}{3} & \frac{1}{3} & -\frac{1}{3} & -\frac{1}{3} & -1 \\
\frac{1}{3} & 1 & -\frac{1}{3} & \frac{1}{3} & -\frac{1}{3} & \frac{1}{3} & -1 & -\frac{1}{3} \\
\frac{1}{3} & -\frac{1}{3} & 1 & \frac{1}{3} & -\frac{1}{3} & -1 & \frac{1}{3} & -\frac{1}{3} \\
-\frac{1}{3} & \frac{1}{3} & \frac{1}{3} & 1 & -1 & -\frac{1}{3} & -\frac{1}{3} & \frac{1}{3} \\
\frac{1}{3} & -\frac{1}{3} & -\frac{1}{3} & -1 & 1 & \frac{1}{3} & \frac{1}{3} & -\frac{1}{3} \\
-\frac{1}{3} & \frac{1}{3} & -1 & -\frac{1}{3} & \frac{1}{3} & 1 & -\frac{1}{3} & \frac{1}{3} \\
-\frac{1}{3} & -1 & \frac{1}{3} & -\frac{1}{3} & \frac{1}{3} & -\frac{1}{3} & 1 & \frac{1}{3} \\
-1 & -\frac{1}{3} & -\frac{1}{3} & \frac{1}{3} & -\frac{1}{3} & \frac{1}{3} & \frac{1}{3} & 1
\end{pmatrix}.
\end{equation}

The last matrix is the parity matrix for three nodes, which corresponds to creating the GHZ state, it reads
\begin{equation}
G_{3} = \begin{pmatrix}
1 & 0 & 0 & 1 & 0 & 1 & 1 & 0 \\
0 & 1 & 1 & 0 & 1 & 0 & 0 & 1 \\
0 & 1 & 1 & 0 & 1 & 0 & 0 & 1 \\
1 & 0 & 0 & 1 & 0 & 1 & 1 & 0 \\
0 & 1 & 1 & 0 & 1 & 0 & 0 & 1 \\
1 & 0 & 0 & 1 & 0 & 1 & 1 & 0 \\
1 & 0 & 0 & 1 & 0 & 1 & 1 & 0 \\
0 & 1 & 1 & 0 & 1 & 0 & 0 & 1
\end{pmatrix}.
\end{equation}

Now we want to solve the equation
\begin{equation}
    G_{\rm in} =  \begin{pmatrix}
1 & \varepsilon \\
\varepsilon & 1 
\end{pmatrix}^{\otimes 3} = p_{2+}G_{2+} + p_{2-}G_{2-} + p_3 G_3.
\end{equation}

The matrices in this equation have similar structure, hence let us write their first columns in the equation:
\begin{equation}
\begin{pmatrix}
1 \\
\varepsilon \\
\varepsilon \\
\varepsilon^2\\
\varepsilon \\
\varepsilon^2 \\
\varepsilon^2 \\
\varepsilon^3
\end{pmatrix} = 
p_{2+}
\begin{pmatrix}
1 \\
\frac{1}{3} \\
\frac{1}{3} \\
\frac{1}{3} \\
\frac{1}{3} \\
\frac{1}{3} \\
\frac{1}{3} \\
1
\end{pmatrix}
+ p_{2-}
\begin{pmatrix}
1 \\
\frac{1}{3} \\
\frac{1}{3} \\
-\frac{1}{3} \\
\frac{1}{3} \\
-\frac{1}{3} \\
-\frac{1}{3} \\
-1
\end{pmatrix}
+ p_{3}
\begin{pmatrix}
1 \\
0 \\
0 \\
1 \\
0 \\
1 \\
1 \\
0
\end{pmatrix},
\end{equation}
which leads to a simple linear system
\begin{align}
p_{2+} + p_{2-} + p_3 &= 1, \\
\frac 13(p_{2+} + p_{2-}) &= \varepsilon, \\
\frac 13(p_{2+} - p_{2-}) + p_3 &= \varepsilon^2, \\
p_{2+} - p_{2-} &= \varepsilon^3,
\end{align}
with solution given by (\ref{eq:routing3_solution1}--\ref{eq:routing3_solution3}), and additional requirement (\ref{eq:3_participants_sp_1_no_hub_condition}) on entanglement parameter $\varepsilon$.
\end{document}